\documentclass[twocolumn]{aastex631}
\usepackage{booktabs}
\usepackage{xcolor}
\usepackage{float}

\newcommand{\Msun}{\,M_\odot}

\shorttitle{Naked wandering black holes: two candidates}
\begin{document}

\title{A Blind X-Ray–Radio Search for Naked Wandering Black Holes in the Galaxy: Two Candidates and the AGN Background}

\author{Louis Deslauriers}
\affiliation{Department of Physics, Harvard University, Cambridge, Massachusetts 02138, USA}
\author{Michal Zaja\v{c}ek}
\affiliation{Department of Theoretical Physics and Astrophysics, Faculty of Science, Masaryk University, Kotl\'a\v{r}sk\'a 2, 611 37 Brno, Czech Republic}
\author{Daria Harabor}
\affiliation{Department of Physics, Harvard University, Cambridge, Massachusetts 02138, USA}

\begin{abstract}
Cosmological simulations predict wandering black holes (BHs) in Milky-Way-mass galaxies, many without detectable stellar counterparts. Such naked wanderers may reveal themselves through the gas they accrete. We report a blind X-ray–radio search for naked wanderers that accrete while remaining faint in the optical and
infrared. From 101,801 eROSITA-DE eRASS1 sources with no reliable optical/infrared counterpart, 2,184 have NVSS or SUMSS radio associations within 15$''$. High-resolution image vetting leaves no northern candidates. The automated southern selection retains 14 matches, compared with a mean of 2.44 across 100 shifted skies under the same cuts. Selection requires compatible radio morphology, positional consistency, and no cataloged counterpart within 3$''$ of the radio position. Six survivors have RACS positions. Controls with detected hosts predict about 11 active galactic nucleus (AGN) matches in this branch (95$\%$ counting interval 5.2--20), assuming the control rate transfers. Archival vetting leaves follow-up targets, J002216.0$-$431112 and J063519.3$-$333907: compact, persistent radio sources with eROSITA detections and no optical counterpart to $r \approx 24$. J002216 is the cleaner of the two, because J063519 may be a jet knot or hotspot of a neighboring Seyfert~2 galaxy. Background AGN remain plausible for both sources. The illustrative Galactic models require gas denser than the mean at the adopted distances. Chandra imaging can test the X-ray--radio associations, and Long Baseline Array astrometry can search for proper motion. The search gives future censuses a selection procedure, a measured chance-association background, and an AGN estimate.
\end{abstract}


\section{Introduction}\label{sec:intro}

Galaxies grow through mergers, and their central black holes (BHs) need not all reach the nucleus of the remnant. Cosmological simulations therefore predict a population of wandering BHs on long-lived orbits. We use wandering BH for a black hole orbiting away from the galactic nucleus and naked for one without a detectable stellar counterpart. In the Romulus simulations, Milky-Way-mass galaxies can host a few wandering objects above $10^{6}\Msun$ within 10 kpc of the center \citep{Tremmel2018,Ricarte2021}. The abundance at intermediate masses is less certain and depends strongly on BH seed formation and the occupation of infalling dwarf galaxies. Measuring this population would help constrain the merger history of the Galaxy and, at intermediate masses, the formation of BH seeds. Candidates range from off-nuclear tidal disruption events \citep{Lin2018,Jin2025,Yao2025} to dynamical evidence for an intermediate-mass BH (IMBH) in a possible stripped stellar nucleus \citep{Haberle2024}, but these systems lie in external galaxies or remain embedded in stellar environments.

Searches divide naturally by whether a wanderer retains detectable stars. A BH embedded in a surviving stellar cusp may be found through the light and kinematics of a hypercompact cluster \citep{OLeary2009,Merritt2009}. A Milky Way search for such clusters returned a null result \citep{Greene2021}. Stellar associations near the Galactic Center, including IRS 13 and IRS 1W, have also been proposed to harbor IMBHs \citep{2004A&A...423..155M,2024ApJ...970...74P,2024ApJ...975..261H,2025A&A...702A.233L}. In Romulus, most wandering BHs lack a resolved stellar counterpart, while those retaining one lie preferentially at larger halocentric radii \citep{Ricarte2021}. These simulations do not resolve dense nuclear star clusters, so some of these BHs may retain stars. Even so, searches that require a detectable stellar system could miss wanderers whose stars have been stripped or are too faint to identify.

Accretion offers a way to search for these naked wanderers. For a BH moving through the interstellar medium, the Bondi--Hoyle--Lyttleton prescription provides an idealized gas-capture rate \citep{Hoyle1939,Bondi1944,Bondi1952}, although angular momentum and outflows can reduce the rate reaching the inner flow. At low Eddington ratios, accretion is radiatively inefficient \citep{Narayan1994,Yuan2014} and can produce X-rays together with compact radio emission, linked statistically through the fundamental plane of BH activity \citep{Merloni2003,Falcke2004}. The absence of detectable stars does not, however, guarantee faint optical or infrared accretion emission. For wanderers whose accretion emission is also faint in those bands, the observational signature is an X-ray point source with a compact radio counterpart and no optical or infrared counterpart. Background active galactic nuclei (AGN) can share this signature, including infrared-faint radio sources whose hosts are exceptionally faint or undetected \citep{Norris2006,Collier2014}. A reliable search must therefore assess both chance associations and genuine background X-ray--radio sources.
 
Gravitational microlensing can reveal an isolated BH through its deflection of a background star’s light, as demonstrated for the stellar-mass BH OGLE-2011-BLG-0462 \citep{Sahu2022,Lam2022,Sahu2025}. Wide-area X-ray and radio surveys offer a complementary approach to objects accreting from their surroundings. Forecasts have quantified the detectability of isolated IMBHs across Galactic gas environments \citep{Seepaul2022}, while targeted follow-up of radio-selected candidates in external dwarf galaxies illustrates the difficulty of distinguishing wandering BHs from background AGN and other compact sources \citep{Sturm2026}. To our knowledge, no blind Galactic X-ray--radio search for this population has been carried out. The public eRASS1 catalog and arcsecond-resolution southern radio surveys now make one possible.

Here we report such a search. The selection does not assume a BH mass, which enters only the physical interpretation and the model-dependent sensitivity calculations. We test it against independently secure Chandra--radio counterparts, shifted-sky trials, and an AGN estimate derived from host-detected controls. The southern selection yields more matches than expected from chance alignments. Background AGN can account for the six matches with higher-resolution southern radio positions under the control extrapolation. Archival vetting leaves two candidates, J002216.0$-$431112 and J063519.3$-$333907, with compact, persistent radio emission, eROSITA detections, no optical counterpart to $r\approx24$, no cataloged infrared counterpart, and low foreground extinction. At the distances tested, the Galactic accretion models require gas denser than the mean at those heights above the disk. Chandra localization can test the individual X-ray--radio associations, while phase-referenced radio astrometry can test Galactic origin through proper motion and parallax.

\section{Search design and selection criteria}\label{sec:search}

\subsection{X-ray parent and initial radio matching}
\label{sec:production}

We begin with the eROSITA-DE eRASS1 main point-source catalog in the western Galactic hemisphere \citep{Merloni2024}. All selection criteria use eRASS1 positions and positional errors. The deeper DR2 catalog is used only afterward, to characterize individual surviving sources. Counterpart probabilities are taken from the NWAY-based cross-match of \citet{Salvato2025}, in which $p_{\rm any}$ estimates the probability that an X-ray source has at least one genuine counterpart in the optical or infrared comparison catalog. A low value indicates that the cross-match found no reliable counterpart in that catalog. We require $p_{\rm any}<0.17$, the boundary used by \citet{Grotova2025}. The parent sample is also limited to eRASS1 0.2--2.3 keV fluxes above $3\times10^{-14}\,{\rm erg\,s^{-1}\,cm^{-2}}$.

These cuts select 134,931 catalog rows belonging to 101,801 distinct eRASS1 sources. Rows that share a source name have identical position, flux, and $p_{\rm any}$, and we keep one row per source. For each source we keep the nearest NVSS (1.4 GHz) or SUMSS (843 MHz) source within $15\arcsec$, using fixed local copies of the catalogs \citep{Condon1998,Mauch2003}. This yields 1,510 NVSS and 674 SUMSS associations, 2,184 in total. RACS and VLASS enter only afterward, for higher-resolution morphology and astrometry. Both are interferometric surveys: the Rapid ASKAP Continuum Survey (RACS) uses ASKAP at 887.5, 1367.5, and 1655.5 MHz (RACS-low, -mid, and -high), while the Karl G. Jansky Very Large Array Sky Survey (VLASS) covers 2--4 GHz \citep{McConnell2020,Duchesne2024,Duchesne2025,Lacy2020}.

\subsection{Radio-centered counterpart veto}
\label{sec:shared_blankness}

The northern (NVSS) and southern (SUMSS) samples use the same veto. No Gaia DR3, CatWISE2020, or SIMBAD counterpart may lie within $3\arcsec$ of the adopted radio position \citep{Gaia2023,Marocco2021,Wenger2000}. In the south this is the RACS-mid position when available and the SUMSS position otherwise. The veto removes associations whose radio emission already has a plausible ordinary identification.

\subsection{Northern screening}
\label{sec:northern_selection}

The veto leaves 590 of the 1,505 NVSS associations in the original northern matching run. Screening against the VLASS Epoch-1 component catalog and images, followed by source-by-source vetting, leaves no northern candidate. Five further NVSS associations recovered from the local catalogs add none. Appendix~\ref{app:north} gives the complete accounting, including the step from 1,505 to 1,510, and the injection--recovery calibration of the 359 image-level nondetections.

\subsection{Southern selection criteria}
\label{sec:southern_gate}

We apply three criteria to the 674 SUMSS associations. These criteria were fixed before any survivor was inspected.

\begin{enumerate}
    \item \textbf{Radio morphology.} A RACS-mid counterpart within $15\arcsec$ of the SUMSS source must be a single, unflagged component. Without one, the SUMSS source must be unresolved by the catalog deconvolution criterion.
    \item \textbf{Radio-centered counterpart veto.} The source must pass the veto of Section~\ref{sec:shared_blankness}.
    \item \textbf{Positional compatibility.} A RACS-backed source must lie within twice the eRASS1 positional error. A SUMSS-only source, with its less precise centroid, must lie within three times that error.
\end{enumerate}

\begin{figure}[t]
\centering
\includegraphics[width=0.90\columnwidth]
{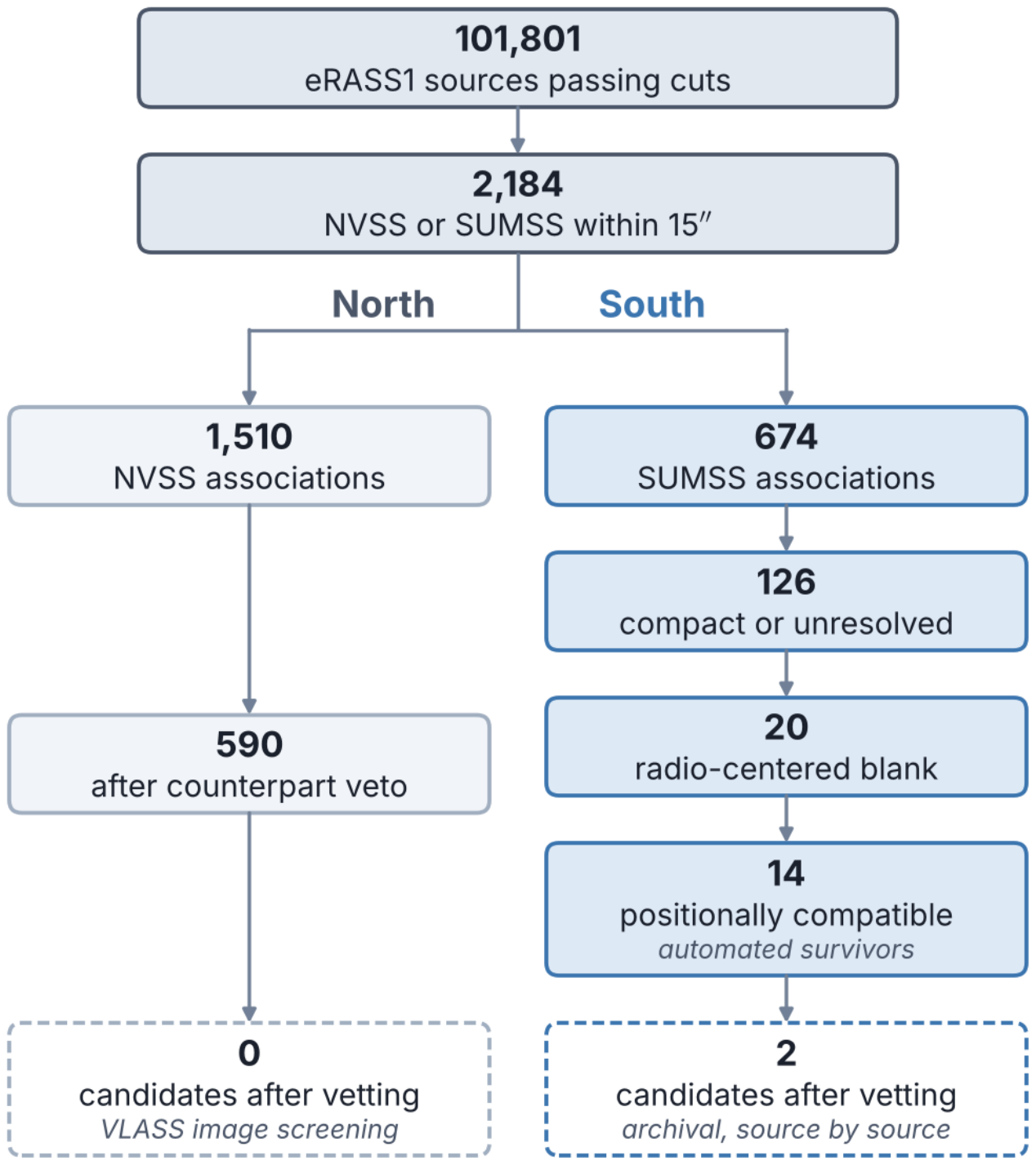}
\caption{Selection funnel. Of 101,801 distinct eRASS1 sources with $p_{\rm any}<0.17$ and $F_{0.2-2.3\,{\rm keV}}>3\times10^{-14}\,{\rm erg\,s^{-1}\,cm^{-2}}$, 2,184 have an NVSS (1,510) or SUMSS (674) association within $15\arcsec$. The counterpart veto leaves 590 of the 1,505 NVSS associations in the original northern run for VLASS screening, and none survives. Five further NVSS associations, audited separately, add no survivor. The southern selection reduces 674 SUMSS associations to 126 compact or unresolved radio sources, 20 passing the radio-centered counterpart veto, and 14 passing the positional cut. Archival vetting of those 14 automated survivors leaves two primary candidates.}
\label{fig:funnel}
\end{figure}

We refer to the RACS-backed sources, which have arcsecond RACS-mid positions, as the higher-resolution radio branch and to the remainder as the SUMSS-only branch. The multipliers define cuts on eRASS1 offsets. Section~\ref{sec:astrometric_calibration} checks the DR2 offsets separately. We impose no radio-flux or spectral-index cut, because neither separates a background AGN from a Galactic accretor. A $30$ mJy veto, for example, would reject our brightest primary candidate. The three criteria leave 126, 20, and 14 sources in turn (Figure~\ref{fig:funnel}). Of the 14 southern automated survivors, two have eRASS1-to-radio separations below 3$''$ at their adopted radio positions. Neither of the two final candidates would pass that fixed positional cut. The shifted-sky calibration in Section~\ref{sec:validation} applies to the error-scaled southern selection.

\section{Empirical validation}\label{sec:validation}

\subsection{Astrometric calibration on secure pairs}
\label{sec:astrometric_calibration}

Nominal catalog uncertainties are not a safe basis for Gaussian tail probabilities, so we calibrate the offset statistic on independently secure associations. Matching the Chandra Source Catalog 2 master table \citep{Evans2024} to RACS-mid within $1\arcsec$ gives 1,871 pairs, and footprint and quality requirements leave 178. Requiring the nearest eROSITA DR2 point source within $15\arcsec$, ${\rm DET\_LIKE}\geq10$, and a finite \texttt{RADEC\_ERR} leaves 64 calibrators. For each we compute
\begin{equation}
R \equiv \frac{\Delta\theta}{\sigma_X},
\label{eq:normalized_offset}
\end{equation}
where $\Delta\theta$ is the X-ray--radio separation and $\sigma_X$ is the DR2 \texttt{RADEC\_ERR}. The selection in Section~\ref{sec:search} used the shallower eRASS1 positions and errors, while the calibration and the candidate values quoted here use DR2. The distribution shows how secure pairs scatter in $R$ and does not calibrate the eRASS1 multipliers directly. Both candidates have DR2 detection likelihoods (25.3 and 117) within the calibrators' range, and we have not tested whether $R$ depends on detection likelihood.

The median, 68th, 80th, 90th, and 95th percentiles of $R$ are 1.03, 1.43, 1.76, 2.07, and 2.91. Eight of the 64 calibrators (12.5\%) exceed $R=2$ and three (4.7\%) exceed $R=3$. J002216 and J063519 have $R=1.23$ and 1.85 (Figure~\ref{fig:validation}a). These values lie between the 50th and 68th percentiles for J002216 and between the 80th and 90th percentiles for J063519.

\subsection{Shifted-sky chance associations}
\label{sec:shifted_sky}

\begin{figure*}[t]
\centering
\includegraphics[width=0.92\textwidth]
{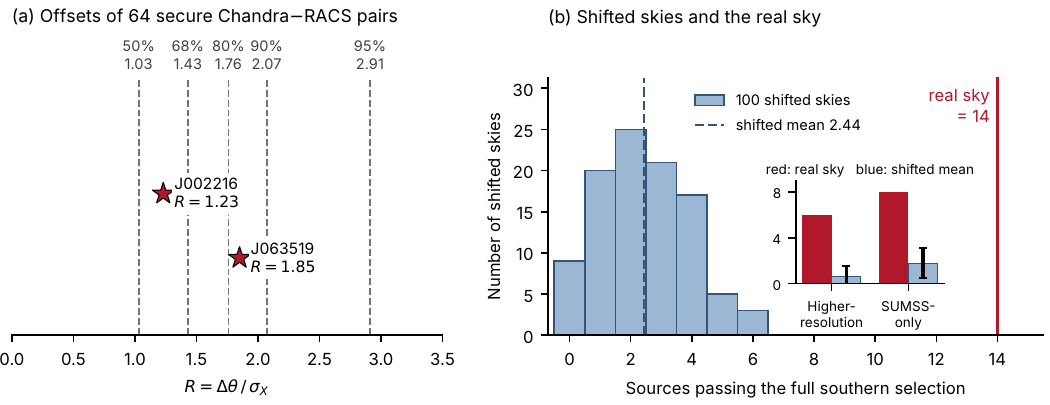}
\caption{Empirical validation of the automated selection. (a) Percentiles of $R=\Delta\theta/\sigma_X$ for 64 independently secure Chandra--RACS associations (dashed lines), with the two primary candidates marked at $R=1.23$ and 1.85. The percentiles come directly from the calibration sample, with no Gaussian form assumed. The vertical placement of the two markers is arbitrary. (b) The automated southern cuts retain 14 sources on the real sky and a mean of 2.44 (range 0–6) across 100 shifted skies. The inset compares real and mean shifted counts in the higher-resolution and SUMSS-only branches. Source-by-source classifications are not applied to the shifted skies. Error bars show the standard deviation over the 100 shifted skies.}
\label{fig:validation}
\end{figure*}

We measure the chance rate by shifting all 101,801 X-ray positions in right ascension and repeating the selection. The 100 shifts come in positive and negative pairs with magnitudes of about $0.5^{\circ}$ to $5^{\circ}$, and declination is held fixed to preserve survey eligibility. The matching radius and the southern criteria were fixed before any shifted sky was evaluated. For the automated southern selection on the real sky and on the 100 shifted skies,
\begin{equation}
N_{\rm real}=14,\qquad
\langle N_{\rm shift}\rangle=2.44,\qquad
\sigma_{\rm shift}=1.49.
\label{eq:shift_result}
\end{equation}
The southern counts in the shifted skies range from 0 to 6. None of the 100 trials reaches the southern real-sky count of 14 (Figure~\ref{fig:validation}b). These trials estimate chance alignments for the automated southern cuts. They do not include northern screening or archival vetting.

The higher-resolution branch holds six real survivors against a shifted mean of 0.65, and the SUMSS-only branch holds eight against 1.79. The SUMSS-only branch contributes most of the estimated chance matches. The shifted skies cannot count AGN whose X-ray and radio emission are physically related, because those pairs exist only in the real sky.

\subsection{Background AGN from host-detected controls}
\label{sec:agn_controls}

Infrared-faint radio sources are radio-loud AGN with weak optical and infrared emission \citep{Norris2006,Collier2014,Singh2017}, and they can pass every automated criterion. We estimate their number in the higher-resolution branch, which contains both candidates, from host-detected radio-source controls, which we assume to be AGN-dominated. The comparison sample consists of the six RACS-backed automated survivors. The shifted skies give a separate chance-alignment mean of 0.65 for that sample.

The controls are RACS-backed radio sources that pass criterion~1 and have a CatWISE2020 object within $3\arcsec$ of the radio position. We bin them by the $W1$ magnitude of that object and apply criterion~3 and the parent-sample cuts to the real and the 100 shifted X-ray catalogs (Table~\ref{tab:agn}). In the three bins with $W1>17.5$, $N_{\rm match}=12$ of $N_{\rm control}=7683$ radio sources have an X-ray match in the parent sample, against $\langle N_{\rm chance}\rangle=1.11$ expected by chance from the shifted skies. We estimate the effective search exposure $N_{search}\simeq7777$ by multiplying the 8,878 radio sources without a CatWISE counterpart by a factor of 0.876 for the additional Gaia and SIMBAD vetoes. The expected AGN count is
\begin{equation}
N_{\rm AGN}=N_{\rm search}\,
\frac{N_{\rm match}-\langle N_{\rm chance}\rangle}
     {N_{\rm control}},
\label{eq:nagn}
\end{equation}
which gives $N_{\rm AGN}=11.0$. The 95\% range of 5.2 to 20 follows from the exact Poisson interval on the 12 control matches, 6.2 to 21.0 \citep{Garwood1936}, with the same chance subtraction and scaling.

The estimate assumes that the control match rate transfers to sources without a detected host, which these data cannot test. If sources without detected hosts are less likely to enter the X-ray sample, the extrapolation will overestimate AGN contamination. The direction of the bias remains uncertain. Using only the faintest control bin, which has a single match, gives $N_{\rm AGN}\approx6$. In either case ordinary AGN can account for all six survivors in this branch, and we detect no excess beyond the AGN expectation. The comparison concerns counts before the source-by-source vetting of Section~\ref{sec:candidates}, not the nature of either candidate.

\begin{deluxetable}{lccc}
\tabletypesize{\small}
\tablewidth{0pt}
\tablecaption{Parent-sample X-ray matches of host-detected controls\label{tab:agn}}
\tablehead{\colhead{Host $W1$} & \colhead{$N_{\rm radio}$} & \colhead{Real sky} & \colhead{Shifted mean}}
\startdata
17--17.5 & 5,246 & 9 & 0.56 \\
17.5--18 & 3,958 & 5 & 0.61 \\
18--18.5 & 2,628 & 6 & 0.39 \\
18.5--20 & 1,097 & 1 & 0.11 \\
None$^{a}$ & 8,878 & 6 & 0.81 \\
None$^{b}$ & $\sim 7{,}777$ & 6 & 0.65 \\
\enddata
\tablecomments{RACS-backed radio sources passing criterion~1, matched under criterion~3 to X-ray sources in the parent sample of Section~\ref{sec:production}. The shifted mean is over the same 100 shifted skies as Section~\ref{sec:shifted_sky}. Equation~(\ref{eq:nagn}) pools the three rows with $W1>17.5$. $^a$No CatWISE object within $3\arcsec$. $^b$Search sample after the CatWISE, Gaia, and SIMBAD vetoes. The radio exposure is estimated as $8878\times 0.876$.}
\end{deluxetable}

\section{Archival vetting and candidate sample}
\label{sec:candidates}

\subsection{Archival dispositions}
\label{sec:archival_dispositions}

We examined each of the 14 survivors with higher-resolution radio data, DR2 positions and fluxes, deeper optical and infrared catalogs and images, SIMBAD, Milliquas \citep{Flesch2023}, low-frequency radio catalogs \citep{HurleyWalker2017,HurleyWalker2022}, and archival pointed X-ray coverage (Appendix Table~\ref{tab:disposition}). These checks are not applied to the shifted skies and do not alter the automated count.

Six SUMSS-only sources are resolved into multiple components or identified with a known radio galaxy, and one is not recovered in DR2. J162138.9$-$734934 and J185751.7$-$760136 both passed criterion 3 with eRASS1 normalized offsets of 1.81 and 1.59 at the RACS-mid positions. The later DR2 check gave $R=2.17$ and 2.82, respectively. Such offsets occur among the secure DR2 pairs. J185751.7$-$760136 also has a Legacy Surveys DR10 object with $r=23.7$ mag at $0\farcs04$ from the radio position and is rejected. J162138.9$-$734934 has a $G=16.6$ mag Gaia DR3 star \citep{Gaia2023} about $11\arcsec$ from its eRASS1 position and $21\arcsec$ from the radio source, which could account for the X-ray emission, and is given lower follow-up priority. Two further sources have an optical or near-infrared counterpart within about $1\arcsec$ of the radio position. One of these, J174546.3$-$674213, has a VHS source with $K_s=18.24\pm0.29$ mag at $1\farcs0$ and faint extended emission in deeper images, consistent with a red galaxy. J071749.3$-$821650 remains marginal. It is recovered in DR2 but has no RACS counterpart within $15\arcsec$ despite a SUMSS peak of 7.6 mJy, which requires image-level examination. Appendix~\ref{app:dispositions} lists all 14 dispositions. Appendix~\ref{sec:worked_contaminant} shows how J032349.0$-$312016 passes the automated cuts when its optical nucleus is displaced from the low-resolution radio centroid.

\subsection{Two primary candidates}
\label{sec:primary_candidates}

Both primary candidates are in the SUMSS footprint (Table~\ref{tab:primary}). We rank J002216 first. Each has a point-like DR2 detection, compact radio emission at higher resolution, and no Legacy Surveys DR10 object within $2\farcs5$ of the radio position. We quote no near-infrared limit for either source.

J002216 has flux densities of 41.9, 33.2, and 34.2 mJy in RACS-low, -mid, and -high and is unresolved in RACS-high. Its circular polarization is $|V|/I<1.4\%$ ($3\sigma$), below typical pulsar levels. DELVE imaging at the radio position shows no source to a local $5\sigma$ depth of $r\approx24.3$ mag. A red CatWISE source lies $8\farcs9$ away, and no RACS-high core is detected there to 0.49 mJy ($3\sigma$) or at the mirror position expected for a counter-lobe.

J063519 has a plausible extragalactic identification. The Seyfert~2 galaxy LEDA~673508 ($z=0.03492$) lies $32\farcs2$ away, about 22 kpc in projection, and RACS-low groups the candidate with a 5.74 mJy component on that nucleus. The RACS-mid, RACS-high, and VLASS flux densities suggest $S_\nu\propto\nu^{-1}$, although the measurements are not simultaneous. A spectrum this steep is typical of optically thin AGN emission, so the candidate may be a jet knot or hotspot of LEDA~673508. VLASS shows no compact core at the nucleus and no jet or bridge along the connecting line, which is the main evidence against that reading. Quiescent V404~Cyg has also shown brief steep-spectrum episodes \citep{Rana2016}. J063519 is compact at a consistent position in three VLASS epochs spanning 5.2 yr (2.80, 2.54, and 2.72 mJy), and its DR2 detection likelihood is 117 against 31 in eRASS1. DELVE shows no source to $r\approx24.2$ mag. Its circular polarization has not been measured, so a pulsar origin is not excluded for this source.

\begin{table}[H]
\centering
\caption{Measured properties of the two primary candidates}
\label{tab:primary}
\scriptsize
\setlength{\tabcolsep}{2.5pt}
\begin{tabular}{lcc}
\toprule
\textbf{Measured quantity} & \textbf{J002216} & \textbf{J063519} \\ 
\midrule
RA (deg) & 5.565592 & 98.831234 \\
Dec (deg) & $-$43.187333 & $-$33.651064 \\
Position reference & RACS-high & VLASS \\
$(l,b)$ (deg) & (321.3, $-$72.9) & (242.3, $-$17.7) \\
\multicolumn{3}{l}{\textit{X-ray, 0.2--2.3 keV}$^{a}$} \\
eRASS1 $F_X$ (DET\_LIKE) & 4.69 (8.1) & 10.1 (31.0) \\
DR2 $F_X$ (DET\_LIKE) & $5.10\pm1.5$ (25.3) & $11.0\pm1.6$ (117) \\
DR2 RADEC\_ERR, offset & $4\farcs28$, $5\farcs28$ & $2\farcs22$, $4\farcs10$ \\
$p_{\mathrm{any}}$ & 0.001873 & 0.000044 \\
eRASS1 error, offset$^{f}$ & $13\farcs96$, $4\farcs80$ & $3\farcs48$, $3\farcs14$ \\
eRASS1 $R$ & 0.34 & 0.90 \\
DR2 $R$ & 1.23 & 1.85 \\
\multicolumn{3}{l}{\textit{Radio flux density} (mJy)$^{b}$} \\
SUMSS 843 MHz & $41.3\pm1.7$ & $20.7\pm2.2^{c}$ \\
RACS-low 887.5 MHz & $41.9\pm0.6$ & $8.80\pm0.40^{d}$ \\
RACS-mid 1367.5 MHz & 33.2 & 6.05 \\
RACS-high 1655.5 MHz & 34.2 & 6.41 \\
VLASS 3 GHz$^{e}$ & no coverage & 2.80/2.54/2.72 \\
$|V|/I$, RACS-high & $<1.4\%$ ($3\sigma$) & not measured \\
\multicolumn{3}{l}{\textit{Optical, at the radio position}} \\
DELVE $r$ (AB mag, $5\sigma$) & $>24.3$ & $>24.2$ \\
$A_r$ (mag) & 0.017 & 0.207 \\
Nearest optical object & $8\farcs5$ & $16\farcs8$ \\
\bottomrule
\end{tabular}
\vspace{3pt}
\parbox{0.96\columnwidth}{\scriptsize
\textit{Note.} All values are measured in the stated band and none is converted. $^a$Fluxes in $10^{-14}$ erg\,s$^{-1}$\,cm$^{-2}$. $^b$Uncertainties are the catalog values. Those for RACS-low are statistical and become 3.5 and 1.2 mJy when the catalog's flux-scale term is included. The RACS-mid and RACS-high catalogs list no flux-density uncertainties. SUMSS values are integrated fluxes. $^c$Blended with LEDA~673508 in the $45\arcsec$ beam. $^d$Component flux. RACS-low groups it with a 5.74 mJy component on the LEDA~673508 nucleus, for a total of 14.54 mJy. $^e$Image peaks in three epochs over 5.2 yr, each detected at a signal-to-noise ratio of 19--22. $^f$eRASS1 offsets use RACS-mid. DR2
offsets use the radio positions listed above. $R$ is the offset divided by
the X-ray positional error of the corresponding release.}
\end{table}

\subsection{Vetting applied to control AGN}
\label{sec:vetting_controls}

The vetting steps that do not depend on a host can be applied to the 12 controls of Section~\ref{sec:agn_controls} with $W1>17.5$. All 12 remain single components in RACS-low, -mid, and -high. Ten are recovered in DR2, and the two losses have eRASS1 ${\rm DET\_LIKE}\approx7$. All ten have $R\leq1.80$. These steps retain 10 of 12 controls and so would remove few of the AGN expected from Equation~(\ref{eq:nagn}). The deep host search cannot be tested on controls, which have hosts by construction, so vetting has not been shown to make the two candidates cleaner than the automated sample.

We also compare $\log[F_X/(\nu S_\nu)]$ at 843 MHz, using eRASS1 and SUMSS integrated fluxes for candidates and controls alike. Seven of the ten surviving controls lie at or above J002216, and none reaches J063519. A sample of ten cannot exclude AGN with the ratio of J063519, so neither value is diagnostic.

\section{Constraints on a Galactic interpretation}
\label{sec:physical}

\subsection{Radio--X-ray relation}
\label{sec:forward_model}

A Galactic accretor must reproduce the X-ray flux, the radio flux, and the optical nondetection together. The fundamental plane of black hole activity relates $L_R=\nu L_\nu$ at 5 GHz to the 2--10 keV luminosity and the mass \citep{Merloni2003,Falcke2004},
\begin{equation}
\log L_R
=0.60\log L_X
+0.78\log(M/M_\odot)
+7.33,
\label{eq:fundamental_plane}
\end{equation}
with an intrinsic scatter of 0.88 dex in $\log L_R$. For an unabsorbed power law of photon index $\Gamma=2$, $\nu F_\nu$ is constant, so $F_{2-10}/F_{0.2-2.3}=\ln5/\ln11.5=0.659$. The relation then assigns each candidate a distance for a given mass, $d_0\propto M^{0.975}$, which depends on how the RACS-mid flux density is extrapolated to 5 GHz. At $10^4\,M_\odot$ a flat spectrum gives 0.25 kpc for J002216 and 3.7 kpc for J063519, and $S_\nu\propto\nu^{-1}$ gives 1.2 and 19 kpc. One unit of scatter changes any of these model distances by a factor of 12.6. The quiescent relation of \citet{XieYuan2017} predicts 4 to 6 dex less radio luminosity at the same masses and flat-spectrum distances. That relation describes jet-dominated X-ray emission, and its authors exclude quiescent Sgr~A*, whose X-rays arise in extended gas. Agreement with either relation is not evidence for a Galactic BH.

\subsection{Thermal spectra and gas supply}
\label{sec:candidate_compatibility}

We consider four thermal hot-flow models, A to D, whose parameters are listed in Appendix~\ref{app:spectra}. We normalize their spectra \citep{Narayan1994,Yuan2014,Pesce2021} to each observed 0.2--2.3 keV flux for $M=10^4\,M_\odot$ and illustrative distances of 0.25 kpc for J002216 and 1 kpc for J063519 (Appendix Table~\ref{tab:spectra}). The same normalization fixes the predicted optical magnitude, the thermal radio flux, and the mass supply. A compact flow with outer radius $10^3R_S$ (model A) predicts $r=17.1$ for both sources and is excluded by the DELVE limits. Extending the flow to $10^5R_S$ (model B) predicts $r=23.8$ for J002216, against a limit of $r>24.3$, and $r=20.4$ for J063519. Extended flows with weak electron heating (C) or weak magnetic fields (D) are fainter than $r=26$ and satisfy the optical limits at the adopted mass and distances.

The supply follows from the Bondi--Hoyle--Lyttleton rate \citep{Hoyle1939,Bondi1944,Bondi1952},
\begin{equation}
\dot M_{\rm BHL}
=
4\pi\Lambda G^{2}
\frac{M^{2}\rho}
     {(v_{\rm rel}^{2}+c_{s}^{2})^{3/2}},
\label{eq:bhl}
\end{equation}
where $v_{\rm rel}$ is the speed relative to the gas, $c_s$ is the sound speed, and $\Lambda$ is the suppression relative to the ideal rate. For model C with $v_{\rm rel}=20$ km\,s$^{-1}$ and $c_s=15$ km\,s$^{-1}$, J002216 requires $n_{\rm H}=0.49$ cm$^{-3}$ if a rate with $\Lambda=0.15$ is delivered directly to the outer boundary, and 2.8 cm$^{-3}$ if the ideal rate enters at the capture radius and the flow loses mass inward as $\dot M\propto r^{1/2}$. J063519 requires 2.9 and 17 cm$^{-3}$. These densities lie between those of the warm and cold neutral phases and rise steeply with relative speed. Hot gas falls short by four orders of magnitude. No such gas supply has been established at either position. The thermal flow also supplies only 0.76 and 0.12 mJy at 887.5 MHz, against 41.9 and 8.80 mJy observed, so both sources need an additional radio component.

The required gas densities depend on the adopted masses, distances, and accretion models.  At the illustrative distances, J002216 and J063519 lie 0.24 and 0.30 kpc below the plane, where the mean density of neutral and ionized gas near the solar circle is about 0.1 cm$^{-3}$ \citep{DickeyLockman1990,Gaensler2008}. The required densities exceed this mean by factors of 4 to 25 for J002216 and 30 to 200 for J063519, so each source would have to lie inside a cloud that fills a small fraction of the volume at that height. At the fundamental-plane distances of Section~\ref{sec:forward_model} the heights become 0.24--1.1 kpc for J002216 and 1.1--5.8 kpc for J063519. The mean density falls to $\sim10^{-2}$ cm$^{-3}$ at 1 kpc and to $\lesssim10^{-3}$ cm$^{-3}$ in the hot halo beyond \citep{MillerBregman2015}. A halo orbit also implies speeds of order 100 km\,s$^{-1}$ relative to the gas, which raises the required density by a further factor of 66 for direct supply and 16 for supply at the capture radius.

\subsection{Where the search is sensitive}
\label{sec:sensitivity}

\begin{figure*}[t]
\centering
\includegraphics[width=0.85\textwidth]{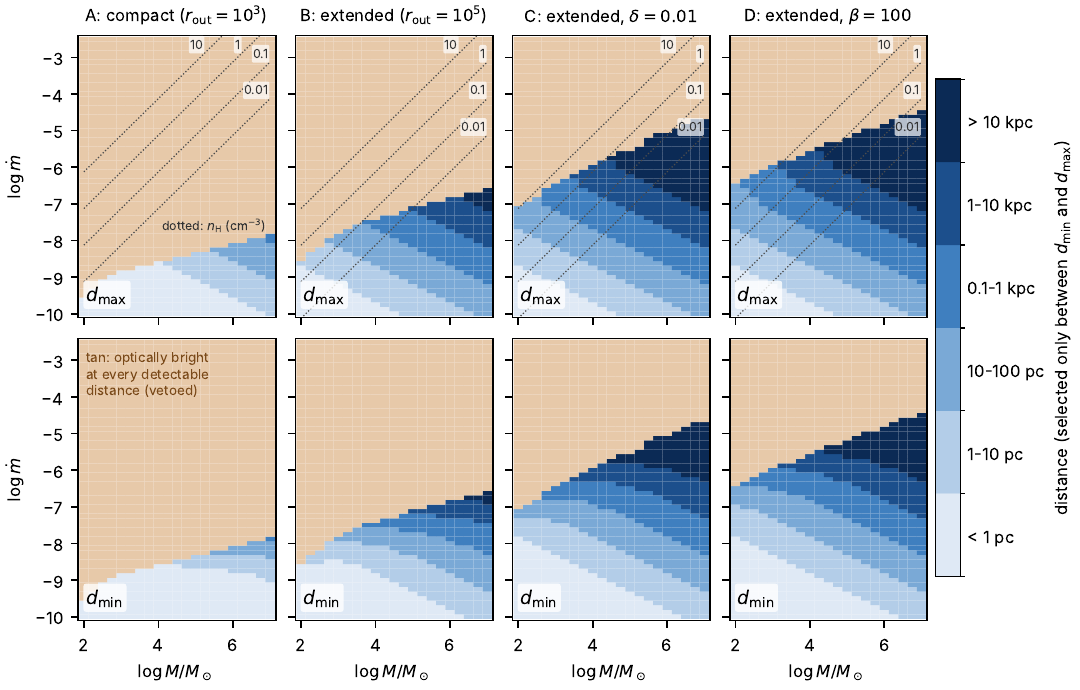}
\caption{Distance interval in which the search selects a hot accretion flow, for the four flow models of Section~\ref{sec:candidate_compatibility} as a function of mass $M$ and Eddington-scaled accretion rate $\dot m=\dot M/\dot M_{\rm Edd}$. Panel titles give each model's defining parameters: $r_{\rm out}$ is the outer radius of the flow in Schwarzschild radii, $\delta$ is the fraction of viscous heating that goes directly to electrons, and $\beta$ is the ratio of gas to magnetic pressure. Unlisted parameters take the model A values $r_{\rm out}=10^3$, $\delta=0.3$, and $\beta=10$ (Appendix~\ref{app:spectra}). Top row: farthest selected distance, set by the X-ray limit of $5\times10^{-14}\,{\rm erg\,s^{-1}\,cm^{-2}}$ or the radio limit of 6 mJy at 843 MHz with Equation~(\ref{eq:fundamental_plane}). Bottom row: nearest selected distance, inside which the source would exceed the optical limit $r=24.2$ or the Gaia, Legacy Surveys, or CatWISE limits of the automated selection. A source is selected only between the two distances. No near-infrared limit is applied. Tan regions are optically bright at every distance where they are detected, or lie above the advection-dominated limit. Dotted lines in the top row are ambient densities in cm$^{-3}$ for $\Lambda=1$, an effective speed of 25 km\,s$^{-1}$, and direct supply.}
\label{fig:sensitivity}
\end{figure*}

For a given flow model and mass, the accretion rate sets the spectrum, and every flux falls as $d^{-2}$. A source is therefore selected only within a distance interval. Closer than a minimum distance it is bright enough in the optical to be vetoed, and beyond a maximum distance its X-ray or radio flux falls below the survey limits. Above a ceiling in accretion rate the interval is empty, because the source is still optically detectable at the distance where its X-rays or radio drop out. Figure~\ref{fig:sensitivity} maps both distances for X-ray and radio limits of $5\times10^{-14}\,{\rm erg\,s^{-1}\,cm^{-2}}$ and 6 mJy at 843 MHz, with Equation~(\ref{eq:fundamental_plane}) for the radio luminosity. The reference X-ray sensitivity for this model differs from the measured-flux cut of $3\times10^{-14}\,{\rm erg\,s^{-1}\,cm^{-2}}$ on the eRASS1 parent sample. The optical screen is $r>24.2$ together with the Gaia, Legacy Surveys, and CatWISE limits of the automated selection, and no near-infrared limit is applied. One decade below the ceiling, the minimum distance is 0.13 to 0.2 times the maximum.

Compact flows (model A) are selected only within 24 pc, even at $10^6\,M_\odot$. Model B reaches 0.14 kpc at $10^4\,M_\odot$ and 6 kpc at $10^6\,M_\odot$. Models C and D reach 3.6 and 6.0 kpc at $10^4\,M_\odot$ and 29 and 50 kpc at $10^5\,M_\odot$. The search is sensitive mainly to extended flows with weak electron heating or weak fields, in which the soft X-rays are bremsstrahlung from the outer flow. The radio horizon depends on the adopted radio–X-ray relation.

\subsection{Population reach}
\label{sec:population_reach}

We derive no abundance limit. To gauge the reach, Appendix~\ref{app:population} places BHs on halo or thick-disk orbits and applies the southern search footprint and the distance interval of Section~\ref{sec:sensitivity}, with all other selection efficiencies set to unity. Under these optimistic efficiencies, a Poisson mean of 21.9 detections, the one-sided 95\% upper value for 14, would correspond to $4.8\times10^3$ halo BHs of $10^7\,M_\odot$ within 10 kpc of the Galactic center, or $3.7\times10^4$ of $10^6\,M_\odot$. These are sensitivity benchmarks, not upper limits, and exceed by three to four orders of magnitude the roughly five wandering BHs above $10^6\,M_\odot$ predicted in the same volume \citep{Tremmel2018,Ricarte2021}. In these models the selection probability depends on how often a wanderer encounters gas dense enough to make it detectable at its speed.

\section{Discussion} \label{sec:discussion}

We have carried out a blind search of the eROSITA sky for accreting BHs without a host, and the search returns a clear excess over chance associations. Fourteen sources survive the automated screen where the shifted skies predict $2.44 \pm 1.49$, and none of the 100 shifted skies reaches 14 (Section~\ref{sec:shifted_sky}). Chance alignment therefore accounts for only a small part of the yield.

Extrapolating from radio sources with faint detected infrared hosts predicts about 11 AGN associations in the RACS-backed branch before archival vetting (Section~\ref{sec:agn_controls}). This branch had six observed matches. The estimate depends on whether the control rate applies to sources without a detected host.

After archival vetting of all 14 survivors, J002216 and J063519 remain the two highest-priority unclassified sources, and J002216 is the cleaner of the two. Each is compact in the radio and has no DELVE counterpart. J063519 has the larger of the two normalized DR2 offsets, at the 80th to 90th percentile of the secure pairs. J063519 is brighter in X-rays relative to its radio emission than every one of the ten vetted controls (Section~\ref{sec:vetting_controls}), but its steep spectrum and its RACS-low grouping with LEDA~673508 make a jet knot or hotspot of that galaxy plausible. At the illustrative distances of 0.25 and 1 kpc used in Section~\ref{sec:candidate_compatibility}, a $10^4\,M_\odot$ accretor would need gas 4 to 200 times denser than the mean at its height above the disk. An optically faint AGN remains the default explanation for each.

A Chandra pointing would localize the X-ray emission to subarcsecond precision and test each association. VLBI would constrain the size and brightness temperature of the radio emission. A Galactic BH moving at 50--200~km~s$^{-1}$ at 1--10~kpc has a proper motion $\mu=v/(4.74\,d)=1$--42~mas~yr$^{-1}$, with $v$ in km~s$^{-1}$ and $d$ in kpc. The archival $3\sigma$ limits of roughly 150 and 300~mas~yr$^{-1}$ are far too coarse to see this, whereas Long Baseline Array (LBA) astrometry reaches the required precision. At 0.25 kpc the parallax of J002216 would be 4 mas, also within reach. A measured proper motion would place a hostless accreting source inside the Galaxy but would not by itself establish the mass or nature of the accretor. A null result at milliarcsecond precision would constrain the Galactic interpretations without excluding distant or slowly moving objects.

Massive BHs wandering through galactic halos are a standard prediction of hierarchical assembly, and none has been confirmed in the Milky Way. The all-sky X-ray and radio surveys now in hand can already produce such candidates, measure the chance-association background directly, and estimate the AGN contamination from controls. It delivers two concrete targets on which a test of Galactic origin is possible today. The procedure gives deeper surveys a reproducible starting point, with each survey measuring its own backgrounds. Combining such searches with precise localization and astrometry offers a route to a Galactic census that does not rely on optical and infrared blankness alone.

\section*{Acknowledgments}

The computations in this work were performed on the FASRC Cannon cluster supported by the FAS Division of Science Research Computing Group at Harvard University. We thank the teams responsible for eROSITA, NVSS, SUMSS, RACS, VLASS, Chandra, Gaia, WISE, and the CDS services that make this archival experiment possible. MZ acknowledges the continuing support of the GA\v{C}R Junior Star grant no. GM24-10599M.

AI disclosure: Claude (Anthropic) and ChatGPT (OpenAI) assisted with writing and checking the analysis and plotting code, and with drafting, editing, and reviewing the manuscript. The authors designed the search, directed the analysis, and made all scientific and editorial decisions. Responsibility for the final manuscript lies entirely with the authors.

\software{Astropy \citep{Astropy2022}, NumPy \citep{Harris2020}, pandas \citep{McKinney2010}, Matplotlib \citep{Hunter2007}}

\bibliography{references}

\begin{thebibliography}{}
\expandafter\ifx\csname natexlab\endcsname\relax\def\natexlab#1{#1}\fi
\providecommand{\url}[1]{\href{#1}{#1}}
\providecommand{\dodoi}[1]{doi:~\href{http://doi.org/#1}{\nolinkurl{#1}}}
\providecommand{\doeprint}[1]{\href{http://ascl.net/#1}{\nolinkurl{http://ascl.net/#1}}}
\providecommand{\doarXiv}[1]{\href{https://arxiv.org/abs/#1}{\nolinkurl{https://arxiv.org/abs/#1}}}

\bibitem[{{Astropy Collaboration} {et~al.}(2022)}]{Astropy2022}
{Astropy Collaboration}, {et~al.} 2022, The Astrophysical Journal, 935, 167,
  \dodoi{10.3847/1538-4357/ac7c74}

\bibitem[{{Bondi}(1952)}]{Bondi1952}
{Bondi}, H. 1952, \mnras, 112, 195, \dodoi{10.1093/mnras/112.2.195}

\bibitem[{{Bondi} \& {Hoyle}(1944)}]{Bondi1944}
{Bondi}, H., \& {Hoyle}, F. 1944, \mnras, 104, 273,
  \dodoi{10.1093/mnras/104.5.273}

\bibitem[{{Collier} {et~al.}(2014)}]{Collier2014}
{Collier}, J.~D., {et~al.} 2014, \mnras, 439, 545,
  \dodoi{10.1093/mnras/stt2485}

\bibitem[{{Condon} {et~al.}(1998){Condon}, {Cotton}, {Greisen}, {Yin},
  {Perley}, {Taylor}, \& {Broderick}}]{Condon1998}
{Condon}, J.~J., {Cotton}, W.~D., {Greisen}, E.~W., {et~al.} 1998, AJ, 115,
  1693, \dodoi{10.1086/300337}

\bibitem[{{Dickey} \& {Lockman}(1990)}]{DickeyLockman1990}
{Dickey}, J.~M., \& {Lockman}, F.~J. 1990, ARA\&A, 28, 215,
  \dodoi{10.1146/annurev.aa.28.090190.001243}

\bibitem[{{Duchesne} {et~al.}(2024){Duchesne}, {Grundy}, {Heald}, {Lenc},
  {Leung}, {McConnell}, {Murphy}, {Pritchard}, {Rose}, {Thomson}, {Wang},
  {Wang}, \& {Whiting}}]{Duchesne2024}
{Duchesne}, S.~W., {Grundy}, J.~A., {Heald}, G.~H., {et~al.} 2024, \pasa, 41,
  e003, \dodoi{10.1017/pasa.2023.60}

\bibitem[{{Duchesne} {et~al.}(2025){Duchesne}, {Ross}, {Thomson}, {Lenc},
  {Murphy}, {Galvin}, {Hotan}, {Moss}, \& {Whiting}}]{Duchesne2025}
{Duchesne}, S.~W., {Ross}, K., {Thomson}, A.~J.~M., {et~al.} 2025, \pasa, 42,
  e038, \dodoi{10.1017/pasa.2025.2}

\bibitem[{{Evans} {et~al.}(2024){Evans}, {Evans}, {Mart{\'\i}nez-Galarza},
  {Miller}, {Primini}, {Azadi}, {Burke}, {Civano}, {D'Abrusco}, {Fabbiano},
  {Graessle}, {Grier}, {Houck}, {Lauer}, {McCollough}, {Nowak}, {Plummer},
  {Rots}, {Siemiginowska}, \& {Tibbetts}}]{Evans2024}
{Evans}, I.~N., {Evans}, J.~D., {Mart{\'\i}nez-Galarza}, J.~R., {et~al.} 2024,
  \apjs, 274, 22, \dodoi{10.3847/1538-4365/ad6319}

\bibitem[{{Falcke} {et~al.}(2004){Falcke}, {K{\"o}rding}, \&
  {Markoff}}]{Falcke2004}
{Falcke}, H., {K{\"o}rding}, E., \& {Markoff}, S. 2004, \aap, 414, 895,
  \dodoi{10.1051/0004-6361:20031683}

\bibitem[{{Flesch}(2023)}]{Flesch2023}
{Flesch}, E.~W. 2023, The Open Journal of Astrophysics, 6, 49,
  \dodoi{10.21105/astro.2308.01505}

\bibitem[{{Gaensler} {et~al.}(2008){Gaensler}, {Madsen}, {Chatterjee}, \&
  {Mao}}]{Gaensler2008}
{Gaensler}, B.~M., {Madsen}, G.~J., {Chatterjee}, S., \& {Mao}, S.~A. 2008,
  PASA, 25, 184, \dodoi{10.1071/AS08004}

\bibitem[{{Gaia Collaboration} {et~al.}(2023){Gaia Collaboration}, {Vallenari},
  {Brown}, {Prusti}, {de Bruijne}, {Arenou}, {Babusiaux}, {Biermann},
  {Creevey}, {Ducourant}, {et~al.}}]{Gaia2023}
{Gaia Collaboration}, {Vallenari}, A., {Brown}, A.~G.~A., {et~al.} 2023, \aap,
  674, A1, \dodoi{10.1051/0004-6361/202243940}

\bibitem[{{Garwood}(1936)}]{Garwood1936}
{Garwood}, F. 1936, Biometrika, 28, 437, \dodoi{10.1093/biomet/28.3-4.437}

\bibitem[{{Greene} {et~al.}(2021){Greene}, {Lancaster}, {Ting}, {Koposov},
  {Danieli}, {Huang}, {Jiang}, {Greco}, \& {Strader}}]{Greene2021}
{Greene}, J.~E., {Lancaster}, L., {Ting}, Y.-S., {et~al.} 2021, ApJ, 917, 17,
  \dodoi{10.3847/1538-4357/ac0896}

\bibitem[{{Grotova} {et~al.}(2025){Grotova}, {Rau}, {Salvato}, {Buchner},
  {Goodwin}, {Liu}, {Malyali}, {Merloni}, {Tub{\'\i}n-Arenas}, {Homan},
  {Krumpe}, {Nandra}, {Shirley}, {Anderson}, {Arcodia}, {Bahic}, {Baldini},
  {Buckley}, {Ciroi}, {Kawka}, {Masterson}, {Miller-Jones}, \& {Di
  Mille}}]{Grotova2025}
{Grotova}, I., {Rau}, A., {Salvato}, M., {et~al.} 2025, \aap, 693, A62,
  \dodoi{10.1051/0004-6361/202451253}

\bibitem[{{H{\"a}berle} {et~al.}(2024){H{\"a}berle}, {Neumayer}, {Seth},
  {et~al.}}]{Haberle2024}
{H{\"a}berle}, M., {Neumayer}, N., {Seth}, A., {et~al.} 2024, Nature, 631, 285,
  \dodoi{10.1038/s41586-024-07511-z}

\bibitem[{{Harris} {et~al.}(2020){Harris}, {Millman}, {van der Walt},
  {et~al.}}]{Harris2020}
{Harris}, C.~R., {Millman}, K.~J., {van der Walt}, S.~J., {et~al.} 2020,
  Nature, 585, 357, \dodoi{10.1038/s41586-020-2649-2}

\bibitem[{{Hosseini} {et~al.}(2024){Hosseini}, {Eckart}, {Zaja{\v{c}}ek},
  {Britzen}, {Bhat}, \& {Karas}}]{2024ApJ...975..261H}
{Hosseini}, S.~E., {Eckart}, A., {Zaja{\v{c}}ek}, M., {et~al.} 2024, \apj, 975,
  261, \dodoi{10.3847/1538-4357/ad7d06}

\bibitem[{{Hoyle} \& {Lyttleton}(1939)}]{Hoyle1939}
{Hoyle}, F., \& {Lyttleton}, R.~A. 1939, Proceedings of the Cambridge
  Philosophical Society, 35, 405, \dodoi{10.1017/S0305004100021150}

\bibitem[{{Hunter}(2007)}]{Hunter2007}
{Hunter}, J.~D. 2007, Computing in Science \& Engineering, 9, 90,
  \dodoi{10.1109/MCSE.2007.55}

\bibitem[{{Hurley-Walker} {et~al.}(2017){Hurley-Walker}, {Callingham},
  {Hancock}, {Franzen}, {Hindson}, {Kapi{\'n}ska}, {Morgan}, {Offringa},
  {Wayth}, {Wu}, {Zheng}, {Murphy}, {Bell}, {Dwarakanath}, {For}, {Gaensler},
  {Johnston-Hollitt}, {Lenc}, {Procopio}, {Staveley-Smith}, {Ekers}, {Bowman},
  {Briggs}, {Cappallo}, {Deshpande}, {Greenhill}, {Hazelton}, {Kaplan},
  {Lonsdale}, {McWhirter}, {Mitchell}, {Morales}, {Morgan}, {Oberoi}, {Ord},
  {Prabu}, {Shankar}, {Srivani}, {Subrahmanyan}, {Tingay}, {Webster},
  {Williams}, \& {Williams}}]{HurleyWalker2017}
{Hurley-Walker}, N., {Callingham}, J.~R., {Hancock}, P.~J., {et~al.} 2017,
  \mnras, 464, 1146, \dodoi{10.1093/mnras/stw2337}

\bibitem[{{Hurley-Walker} {et~al.}(2022){Hurley-Walker}, {Galvin}, {Duchesne},
  {Zhang}, {Morgan}, {Hancock}, {An}, {Franzen}, {Heald}, {Ross}, {Vernstrom},
  {Anderson}, {Gaensler}, {Johnston-Hollitt}, {Kaplan}, {Riseley}, {Tingay}, \&
  {Walker}}]{HurleyWalker2022}
{Hurley-Walker}, N., {Galvin}, T.~J., {Duchesne}, S.~W., {et~al.} 2022, \pasa,
  39, e035, \dodoi{10.1017/pasa.2022.17}

\bibitem[{{Jin} {et~al.}(2025){Jin}, {Li}, {Jiang}, {et~al.}}]{Jin2025}
{Jin}, C.-C., {Li}, D.-Y., {Jiang}, N., {et~al.} 2025, arXiv e-prints,
  \dodoi{10.48550/arXiv.2501.09580}

\bibitem[{{Labaj} {et~al.}(2025){Labaj}, {Ressler}, {Zaja{\v{c}}ek},
  {Pl{\v{s}}ek}, {Ripperda}, \& {Pei{\ss}ker}}]{2025A&A...702A.233L}
{Labaj}, M., {Ressler}, S.~M., {Zaja{\v{c}}ek}, M., {et~al.} 2025, \aap, 702,
  A233, \dodoi{10.1051/0004-6361/202554982}

\bibitem[{{Lacy} {et~al.}(2020){Lacy}, {Baum}, {Chandler}, {et~al.}}]{Lacy2020}
{Lacy}, M., {Baum}, S.~A., {Chandler}, C.~J., {et~al.} 2020, PASP, 132, 035001,
  \dodoi{10.1088/1538-3873/ab63eb}

\bibitem[{{Lam} {et~al.}(2022)}]{Lam2022}
{Lam}, C.~Y., {et~al.} 2022, \apjl, 933, L23, \dodoi{10.3847/2041-8213/ac7442}

\bibitem[{{Lin} {et~al.}(2018){Lin}, {Strader}, {Carrasco}, {et~al.}}]{Lin2018}
{Lin}, D., {Strader}, J., {Carrasco}, E.~R., {et~al.} 2018, Nature Astronomy,
  2, 656, \dodoi{10.1038/s41550-018-0493-1}

\bibitem[{{Maillard} {et~al.}(2004){Maillard}, {Paumard}, {Stolovy}, \&
  {Rigaut}}]{2004A&A...423..155M}
{Maillard}, J.~P., {Paumard}, T., {Stolovy}, S.~R., \& {Rigaut}, F. 2004, \aap,
  423, 155, \dodoi{10.1051/0004-6361:20034147}

\bibitem[{{Marocco} {et~al.}(2021){Marocco}, {Eisenhardt}, {Fowler},
  {Kirkpatrick}, {Meisner}, {Schlafly}, {Stanford}, {Garcia}, {Caselden},
  {Cushing}, {et~al.}}]{Marocco2021}
{Marocco}, F., {Eisenhardt}, P.~R.~M., {Fowler}, J.~W., {et~al.} 2021, \apjs,
  253, 8, \dodoi{10.3847/1538-4365/abd805}

\bibitem[{{Mauch} {et~al.}(2003){Mauch}, {Murphy}, {Buttery},
  {et~al.}}]{Mauch2003}
{Mauch}, T., {Murphy}, T., {Buttery}, H.~J., {et~al.} 2003, MNRAS, 342, 1117,
  \dodoi{10.1046/j.1365-8711.2003.06605.x}

\bibitem[{{McConnell} {et~al.}(2020)}]{McConnell2020}
{McConnell}, D., {et~al.} 2020, \pasa, 37, e048, \dodoi{10.1017/pasa.2020.41}

\bibitem[{{McKinney}(2010)}]{McKinney2010}
{McKinney}, W. 2010, in Proceedings of the 9th Python in Science Conference,
  ed. S.~{van der Walt} \& J.~{Millman}, 56,
  \dodoi{10.25080/Majora-92bf1922-00a}

\bibitem[{{Merloni} {et~al.}(2003){Merloni}, {Heinz}, \& {di
  Matteo}}]{Merloni2003}
{Merloni}, A., {Heinz}, S., \& {di Matteo}, T. 2003, \mnras, 345, 1057,
  \dodoi{10.1046/j.1365-2966.2003.07017.x}

\bibitem[{{Merloni} {et~al.}(2024){Merloni}, {Lamer}, {Liu},
  {et~al.}}]{Merloni2024}
{Merloni}, A., {Lamer}, G., {Liu}, T., {et~al.} 2024, A\&A, 682, A34,
  \dodoi{10.1051/0004-6361/202347165}

\bibitem[{{Merritt} {et~al.}(2009){Merritt}, {Schnittman}, \&
  {Komossa}}]{Merritt2009}
{Merritt}, D., {Schnittman}, J.~D., \& {Komossa}, S. 2009, \apj, 699, 1690,
  \dodoi{10.1088/0004-637X/699/2/1690}

\bibitem[{{Miller} \& {Bregman}(2015)}]{MillerBregman2015}
{Miller}, M.~J., \& {Bregman}, J.~N. 2015, ApJ, 800, 14,
  \dodoi{10.1088/0004-637X/800/1/14}

\bibitem[{{Narayan} \& {Yi}(1994)}]{Narayan1994}
{Narayan}, R., \& {Yi}, I. 1994, \apjl, 428, L13, \dodoi{10.1086/187381}

\bibitem[{{Norris} {et~al.}(2006)}]{Norris2006}
{Norris}, R.~P., {et~al.} 2006, \aj, 132, 2409, \dodoi{10.1086/508275}

\bibitem[{{O'Leary} \& {Loeb}(2009)}]{OLeary2009}
{O'Leary}, R.~M., \& {Loeb}, A. 2009, MNRAS, 395, 781,
  \dodoi{10.1111/j.1365-2966.2009.14611.x}

\bibitem[{{Pei{\ss}ker} {et~al.}(2024){Pei{\ss}ker}, {Zaja{\v{c}}ek}, {Labaj},
  {Thomkins}, {Elbe}, {Eckart}, {Labadie}, {Karas}, {Sabha}, {Steiniger}, \&
  {Melamed}}]{2024ApJ...970...74P}
{Pei{\ss}ker}, F., {Zaja{\v{c}}ek}, M., {Labaj}, M., {et~al.} 2024, \apj, 970,
  74, \dodoi{10.3847/1538-4357/ad4098}

\bibitem[{{Pesce} {et~al.}(2021){Pesce}, {Palumbo}, {Narayan},
  {et~al.}}]{Pesce2021}
{Pesce}, D.~W., {Palumbo}, D. C.~M., {Narayan}, R., {et~al.} 2021, \apj, 923,
  260, \dodoi{10.3847/1538-4357/ac2eb5}

\bibitem[{{Rana} {et~al.}(2016)}]{Rana2016}
{Rana}, V., {et~al.} 2016, \apj, 821, 103, \dodoi{10.3847/0004-637X/821/2/103}

\bibitem[{{Ricarte} {et~al.}(2021){Ricarte}, {Tremmel}, {Natarajan}, {Zimmer},
  \& {Quinn}}]{Ricarte2021}
{Ricarte}, A., {Tremmel}, M., {Natarajan}, P., {Zimmer}, C., \& {Quinn}, T.
  2021, \mnras, 503, 6098, \dodoi{10.1093/mnras/stab866}

\bibitem[{{Sahu} {et~al.}(2022)}]{Sahu2022}
{Sahu}, K.~C., {et~al.} 2022, \apj, 933, 83, \dodoi{10.3847/1538-4357/ac739e}

\bibitem[{{Sahu} {et~al.}(2025){Sahu}, {Anderson}, {Casertano}, {Bond},
  {Dominik}, {Calamida}, {Bellini}, {Brown}, {Ferguson}, \&
  {Rejkuba}}]{Sahu2025}
{Sahu}, K.~C., {Anderson}, J., {Casertano}, S., {et~al.} 2025, \apj, 983, 104,
  \dodoi{10.3847/1538-4357/adbe6e}

\bibitem[{{Salvato} {et~al.}(2025){Salvato}, {Wolf}, {Dwelly}, {Starck},
  {Buchner}, {Shirley}, {Merloni}, {Georgakakis}, {Balzer}, {Brusa}, {Rau},
  {Freund}, {Lang}, {Liu}, {Lamer}, {Schwope}, {Nandra}, \&
  {others}}]{Salvato2025}
{Salvato}, M., {Wolf}, J., {Dwelly}, T., {et~al.} 2025, \aap, 704, A344,
  \dodoi{10.1051/0004-6361/202556142}

\bibitem[{{Seepaul} {et~al.}(2022){Seepaul}, {Pacucci}, \&
  {Narayan}}]{Seepaul2022}
{Seepaul}, B.~S., {Pacucci}, F., \& {Narayan}, R. 2022, \mnras, 515, 2110,
  \dodoi{10.1093/mnras/stac1928}

\bibitem[{{Singh} {et~al.}(2017){Singh}, {Wadadekar}, {Ishwara-Chandra},
  {et~al.}}]{Singh2017}
{Singh}, V., {Wadadekar}, Y., {Ishwara-Chandra}, C.~H., {et~al.} 2017, \mnras,
  470, 4956, \dodoi{10.1093/mnras/stx1536}

\bibitem[{{Sturm} {et~al.}(2026){Sturm}, {Reines}, {Lohfink}, {Bogdan},
  {Kraft}, {Stern}, {Connor}, {Darling}, \& {Molina}}]{Sturm2026}
{Sturm}, M.~R., {Reines}, A.~E., {Lohfink}, A.~M., {et~al.} 2026, \apj, 996,
  41, \dodoi{10.3847/1538-4357/ae1eec}

\bibitem[{{Tremmel} {et~al.}(2018){Tremmel}, {Governato}, {Volonteri},
  {Pontzen}, \& {Quinn}}]{Tremmel2018}
{Tremmel}, M., {Governato}, F., {Volonteri}, M., {Pontzen}, A., \& {Quinn},
  T.~R. 2018, \apjl, 857, L22, \dodoi{10.3847/2041-8213/aabc0a}

\bibitem[{{Wenger} {et~al.}(2000){Wenger}, {Ochsenbein}, {Egret}, {Dubois},
  {Bonnarel}, {Borde}, {Genova}, {Jasniewicz}, {Lalo{\"e}}, {Lesteven}, \&
  {Monier}}]{Wenger2000}
{Wenger}, M., {Ochsenbein}, F., {Egret}, D., {et~al.} 2000, \aaps, 143, 9,
  \dodoi{10.1051/aas:2000332}

\bibitem[{{Xie} \& {Yuan}(2017)}]{XieYuan2017}
{Xie}, F.-G., \& {Yuan}, F. 2017, \apj, 836, 104,
  \dodoi{10.3847/1538-4357/aa5b90}

\bibitem[{{Yao} {et~al.}(2025)}]{Yao2025}
{Yao}, Y., {et~al.} 2025, ApJL, 985, L48, \dodoi{10.3847/2041-8213/add7de}

\bibitem[{{Yuan} \& {Narayan}(2014)}]{Yuan2014}
{Yuan}, F., \& {Narayan}, R. 2014, \araa, 52, 529,
  \dodoi{10.1146/annurev-astro-082812-141003}

\end{thebibliography}

\appendix

\section{Archival dispositions}
\label{app:dispositions}

Table~\ref{tab:disposition} lists the outcome of the archival vetting for each of the 14 southern automated survivors.

\begin{table*}[ht!]
\centering
\caption{Archival dispositions of the 14 southern automated survivors}
\label{tab:disposition}
\scriptsize
\renewcommand{\arraystretch}{1.25}
\setlength{\tabcolsep}{5pt}
\begin{tabular}{@{}llll@{}}
\toprule
\textbf{eRASS1 source} & \textbf{Branch} &
\textbf{Key archival result} & \textbf{Disposition} \\
\midrule
J002216.0$-$431112 & Higher-res. &
Compact radio source; no credible optical/IR counterpart &
Primary candidate \\
J010537.0$-$521932 & Higher-res. &
Optical source $1.09\arcsec$ from the radio position &
Optical counterpart \\
J063519.3$-$333907 & Higher-res. &
\parbox[t]{9.8cm}{\raggedright Compact at a consistent position in three VLASS epochs; no credible optical/IR counterpart; RACS-low groups it with a component on LEDA~673508\strut} &
Primary candidate \\
J071749.3$-$821650 & SUMSS-only &
DR2-recovered X-ray source; no higher-resolution radio recovery &
Marginal \\
J162138.9$-$734934 & Higher-res. &
\parbox[t]{9.8cm}{\raggedright DR2 position gives $R=2.17$; $G=16.6$ mag Gaia DR3 star about $11\arcsec$ from the eRASS1 position\strut} &
Deprioritized \\
J174546.3$-$674213 & Higher-res. &
\parbox[t]{9.8cm}{\raggedright VHS source ($K_s=18.24\pm0.29$ mag) $1\farcs0$ from the radio position; faint extended emission in deeper images\strut} &
Near-IR counterpart \\
J185751.7$-$760136 & Higher-res. &
\parbox[t]{9.8cm}{\raggedright DR2 position gives $R=2.82$; Legacy Surveys DR10 object ($r=23.7$ mag) $0\farcs04$ from the radio position\strut} &
Rejected \\
J010517.1$-$523644 & SUMSS-only &
RACS-high source requires two Gaussian components &
Radio structure \\
J023639.6$-$493313 & SUMSS-only &
Multi-component RACS-low emission &
Radio structure \\
J032349.0$-$312016 & SUMSS-only &
Radio emission identified with a cataloged radio galaxy (NVSS/GLEAM/2dFGRS) &
Known radio galaxy \\
J061623.4$-$393052 & SUMSS-only &
Multi-component RACS-low emission &
Radio structure \\
J125707.5$-$312439 & SUMSS-only &
Multi-component RACS-low emission &
Radio structure \\
J185035.4$-$782946 & SUMSS-only &
RACS-mid fit requires 11 Gaussian components &
Radio structure \\
J231938.9$-$463337 & SUMSS-only &
Borderline eRASS1 association; no corresponding DR2 recovery &
Spurious or transient \\
\bottomrule
\end{tabular}
\vspace{3pt}
\parbox{0.96\textwidth}{\scriptsize
\textit{Note.} ``Primary candidate'' denotes a source retained for
follow-up because the available archival data do not provide a
conventional stellar, extragalactic, or radio-structural
classification. It does not denote a BH identification.}
\end{table*}

\section{A worked radio-galaxy contaminant}
\label{sec:worked_contaminant}

J032349.0$-$312016 demonstrates why the automated and classification stages must remain separate. In eRASS1 the X-ray position lies $4.90\arcsec$ from the SUMSS centroid, 1.16 times the eRASS1 positional uncertainty. The deeper DR2 catalog also contains a point-like X-ray source (${\rm DET\_LIKE}=21.1$) $6.64\arcsec$ from the same radio source, and GLEAM and GLEAM-X detections confirm persistent low-frequency radio emission. The source therefore satisfies the automated morphology, blankness, and positional requirements.

The source nevertheless has a conventional extragalactic identification. SIMBAD associates the radio emission with NVSS J032348$-$312028, classified as a radio galaxy, with aliases TGSSADR J032348.4$-$312029, GLEAM J032347$-$312018, and 2dFGRS TGS472Z132. The cataloged galaxy position lies approximately $15\arcsec$ from the SUMSS centroid. A counterpart veto evaluated at a low-resolution radio position can miss the host of an extended radio source whose optical nucleus is displaced from the radio centroid. J032349 is therefore rejected as a known radio galaxy. Shifted skies measure random overlays and cannot count background AGN whose X-ray and radio emission are physically related.

\section{Thermal spectra of the two candidates}
\label{app:spectra}

Table~\ref{tab:spectra} lists the predictions of the four flow models used in Section~\ref{sec:candidate_compatibility}.

\begin{table*}[ht!]
\centering
\caption{X-ray-normalized thermal spectra and their conditional gas requirements}
\label{tab:spectra}
\scriptsize
\renewcommand{\arraystretch}{1.15}
\setlength{\tabcolsep}{8pt}
\begin{tabular}{llccccc}
\toprule
\textbf{Source} & \textbf{Model} & $r$ (AB) & $K_s$ (Vega) & $S_{887}^{\rm thermal}$ (mJy) & $n_{\rm H}^{\rm out}$ (cm$^{-3}$) & $n_{\rm H}^{\rm cap}$ (cm$^{-3}$) \\
\midrule
J002216 & A & 17.1 & 12.7 & 1.270 & 0.29 & 17 \\
J002216 & B & 23.8 & 19.0 & 0.817 & 0.49 & 2.8 \\
J002216 & C & 28.2 & 25.3 & 0.764 & 0.49 & 2.8 \\
J002216 & D & 28.3 & 26.2 & 0.301 & 0.51 & 2.9 \\
J063519 & A & 17.1 & 12.7 & 0.078 & 0.8 & 45 \\
J063519 & B & 20.4 & 15.8 & 0.115 & 2.9 & 16 \\
J063519 & C & 26.2 & 21.2 & 0.116 & 2.9 & 17 \\
J063519 & D & 27.3 & 23.4 & 0.063 & 3.0 & 17 \\
\bottomrule
\end{tabular}
\vspace{3pt}
\parbox{0.96\textwidth}{\scriptsize
\textit{Note.} All models assume $M=10^4\,M_\odot$, with illustrative distances of 0.247 kpc for J002216 and 1 kpc for J063519, and match the observed 0.2--2.3 keV flux. Model A has $r_{\rm out}=10^3R_S$, electron heating fraction $\delta=0.3$, and gas-to-magnetic pressure ratio $\beta=10$. Model B has $r_{\rm out}=10^5R_S$. Model C is B with $\delta=0.01$. Model D is B with $\beta=100$. All use $\dot M\propto r^{1/2}$ inside the flow. Densities assume $v_{\rm rel}=20$ km\,s$^{-1}$ and $c_s=15$ km\,s$^{-1}$. $n_{\rm H}^{\rm out}$ supplies the outer boundary directly with $\Lambda=0.15$. $n_{\rm H}^{\rm cap}$ supplies the ideal rate ($\Lambda=1$) at the capture radius and continues the same mass-loss profile inward. These are alternative boundary assumptions, not measured densities. $S_{887.5}^{\mathrm{thermal}}$ is the predicted thermal flux density at 887.5 MHz. The observed RACS-low component flux densities are 41.9 and 8.80 mJy.}
\end{table*}

\section{Northern screening} \label{app:north}\label{app:northern}

The original northern matching run returned 1,505 NVSS associations. The radio-centered counterpart veto of Section~\ref{sec:search} leaves 590 of them for high-resolution screening. Matching against the fixed local catalogs later recovered five further NVSS associations that the earlier live queries had missed, giving the 1,510 used in the main text. These five were audited under the same criteria and add no survivor.

Screening of the 590 sources uses the VLASS Epoch~1 component catalog and the VLASS images. Of these, 226 have a cataloged VLASS component. For 25 the component lies within 3$''$ of the X-ray position, and for the other 201 it is offset. The remaining 364 have no component in that catalog but lie within VLASS image coverage.

The same image-level compact-source statistic is applied to the 201 offset cases and to the 364 unmatched positions. In 38 of the offset cases the image contains an inner peak, and each of these peaks tracks the known offset component, so none is an independent compact core. Image analysis at the 364 unmatched positions recovers five sources and leaves 359 nondetections. Individual morphology, astrometry, and counterpart checks reject all 25 close catalog matches and all five image recoveries. No northern source enters the candidate sample.

The 359 image-level nondetections are not assumed complete. We injected artificial point sources at these positions, using 1,073 valid epoch images and 6,438 injection rows that include zero-flux controls. An injected source counts as recovered when the maximum local signal-to-noise ratio within 3$''$ of its position is at least five. The recovery fractions are 17.0$\%$, 73.5$\%$, 93.3$\%$, 98.9$\%$, and 99.4$\%$ at 0.50, 0.75, 1.00, 1.50, and 2.00 mJy. The image screen thus misses most point sources near 0.5 mJy, recovers most at 1 mJy, and recovers nearly all at 1.5 mJy and above. These fractions describe this image step, averaged over the tested fields and epochs. They are neither the total northern selection efficiency nor a completeness estimate for the southern branch.

\section{Population benchmarks}
\label{app:population}

We place BHs on isotropic halo orbits, with galactocentric radii drawn uniformly between 0.5 and 20 kpc, or in a co-rotating thick disk. We assign gas phases by volume filling factor and apply the southern search footprint (18\% of the sky) and the distance interval of Section~\ref{sec:sensitivity}. The morphology, positional, and $p_{\rm any}$ efficiencies are set to unity, so the true probabilities are lower. Averaged over all halo BHs, the selection probability is at most $2.3\times10^{-3}$, at $10^7\,M_\odot$, and $3.0\times10^{-4}$ at $10^6\,M_\odot$. Nearly all selected BHs lie within 10 kpc of the Galactic center, which holds 49\% of the halo population, so the probability averaged over that inner population is twice as large, $4.6\times10^{-3}$ and $6.0\times10^{-4}$. For disk orbits at $10^6\,M_\odot$ the corresponding probability is $1.4\times10^{-3}$. Dividing 21.9, the one-sided 95\% Poisson upper value for 14 detections, by these probabilities gives $4.8\times10^3$ and $3.7\times10^4$ halo BHs and $1.6\times10^4$ disk BHs within 10 kpc. The count of 14 is used only to illustrate the sensitivity of the model survey. The benchmark also assumes unit efficiency for several selection steps.

\bibliographystyle{aasjournal}

\end{document}